\documentclass[aps,prb,reprint,superscriptaddress,floatfix]{revtex4-2}
\usepackage[utf8]{inputenc}
\usepackage{amsmath,amssymb,amsthm}
\usepackage{graphicx,booktabs}
\usepackage{xcolor}
\usepackage[colorlinks=true,linkcolor=blue!50!black,citecolor=blue!50!black,urlcolor=blue!50!black]{hyperref}

\newcommand{\showstatus}{1}
\newcommand{\status}[1]{\ifnum\showstatus=1{\color{red!60!black}\footnotesize\textsf{[#1]}}\fi}
\newcommand{\nota}[1]{\ifnum\showstatus=1\par\noindent\fcolorbox{blue!50!black}{blue!4}{\parbox{\dimexpr\columnwidth-2\fboxsep-2\fboxrule}{\footnotesize\textsf{NOTE (draft only).} #1}}\par\fi}
\newcommand{\todo}[1]{\ifnum\showstatus=1\par\noindent\fcolorbox{orange!70!black}{orange!6}{\parbox{\dimexpr\columnwidth-2\fboxsep-2\fboxrule}{\footnotesize\textsf{TO DO.} #1}}\par\fi}

\renewcommand{\Re}{\operatorname{Re}}

\newcommand{\bq}{\mathbf{q}}
\newcommand{\bk}{\mathbf{k}}
\newcommand{\bv}{\mathbf{v}}
\newcommand{\zb}{\bar z}
\newcommand{\Minv}{M^{-1}}
\newtheorem{lemma}{Lemma}

\newcommand{\pIII}{\mathsf{p3}}

\newcommand{\pIV}{\mathsf{p4}}
\newcommand{\pIVm}{\mathsf{p4m}}

\newcommand{\pVI}{\mathsf{p6}}
\newcommand{\pVIm}{\mathsf{p6m}}

\begin{document}
\title{Fermi-sea topology changes and Lifshitz transitions at high-symmetry points and lines in two dimensions: a case-by-case study of five wallpaper groups}

\author{Gonzalo Moyano Revello}
\email{moyanorevellogonzalo@gmail.com}
\affiliation{Facultad de Ingeniería y Ciencias Agrarias, Pontificia Universidad Católica Argentina, Av. Alicia Moreau de Justo 1500, (C1107AAZ) Buenos Aires, Argentina}
\author{Guillermo R. Zemba}
\email{grzemba@gmail.com}
\affiliation{Facultad de Ingeniería y Ciencias Agrarias, Pontificia Universidad Católica Argentina, Av. Alicia Moreau de Justo 1500, (C1107AAZ) Buenos Aires, Argentina}
\affiliation{Departamento de Física Teórica de Interacciones Fundamentales y Sistemas Complejos, Laboratorio Tandar, Comisión Nacional de Energía Atómica, Av. Libertador 8250, (C1429BNP) Buenos Aires, Argentina}


\begin{abstract}
In a two-dimensional free-fermion system, the geometry of momentum space determines by itself both the allowed topologies of the Fermi sea and the local forms of the dispersion relation near high-symmetry points of the Brillouin zone. Viewing Fermi seas as subsets of the flat orbifold $\mathbb{R}^2/\Gamma$, where $\Gamma$ is the momentum-space wallpaper group and high-symmetry points become cone points or mirror corners, 
Lifshitz transitions correspond to topological changes of the sea in the orbifold as the filling fraction $\nu$ varies from $0$ to $1$. We examine this correspondence case-by-case for five wallpaper groups: the purely rotational groups 
$\pIII,\pIV$ and $\pVI$
and the mirror-containing groups $\pIVm$ and $\pVIm$. For each high-symmetry point, we present the constrained local dispersion relation (including the Fermi velocity, inverse effective-mass tensor, and higher-order terms), fine-tuning conditions, sequences of Fermi-sea topologies as $\nu$ crosses critical values, their orbifold interpretation and an explicit tight-binding model. 
Our results match prior catastrophe-theory and symmetry classifications where they overlap while extending them in several aspects: showing that a monkey saddle at $\Gamma$ in $\pIII$ requires broken time-reversal symmetry (with an explicit realization); mapping the orbifold topology sequences across the $X_9$ modulus in $\pVI$; identifying a single-tuning degenerate point at $\Gamma$ in $\pVI$ that splits into thirteen critical points on a hexagonally warped ring and connects to the ``Mexican hat'' dispersion of monolayer gallium chalcogenides; and determining tuning costs along mirror lines, where mirrors lower costs for multi-direction flat dispersions, forbid $E_7$ and $E_8$ singularities, and host monkey saddles in square and hexagonal lattices.
\end{abstract}
\maketitle

\section{Introduction}

A simple problem to focus on the geometric effects of quantum particle motion is to
consider the propagation of 
free spinless fermions moving on a two-dimensional background lattice that has no electric properties. Two questions can then be answered from the geometry of momentum space alone, without any dynamical input: (1) which topologies the Fermi sea can have, and (2) which local forms the dispersion relation can take near the high-symmetry points of the Brillouin zone. This geometric (or kinematical) picture is complementary to band theory, which supplies the detailed (dynamical) spectrum of a given material but requires large-scale numerical computation \cite{AshcroftMermin}. Whether a particular local form is realized in a given material depends on the dynamics and is not addressed here.

The first question was answered by one of us in \cite{Zemba2025}: Fermi seas are subsets of the flat orbifold $\mathbb{R}^2/\Gamma$, where $\Gamma$ is the crystallographic (wallpaper) group acting in momentum space. Its high-symmetry points become cone points and mirror corners of the orbifold, and the natural control parameter is the filling fraction $\nu=N/N_c$, the number of particles per unit cell, which fixes the size of the sea. A Lifshitz transition \cite{Lifshitz1960,Blanter1994,Volovik2017} is a change of the topology class of the sea inside the orbifold as $\nu$ varies.

The second question concerns the expansion of the dispersion relation around a point $\bk_0$: its first coefficient is the Fermi velocity, the second the inverse effective-mass tensor, and the higher ones control what happens when the effective mass diverges along some direction. The local symmetry of $\bk_0$ decides which coefficients can be nonzero. When several critical points of the dispersion are tuned to coincide, several Lifshitz transitions occur at once and the point is degenerate \cite{VanHove1953}. Such higher-order points have been identified in biased bilayer graphene \cite{Shtyk2017} and in Sr$_3$Ru$_2$O$_7$ \cite{Efremov2019}, and are reviewed in Ref.~\cite{Classen2025}. Chandrasekaran {\it et al.}\ \cite{Chandrasekaran2020} classified them with catastrophe theory, using Arnold's singularities \cite{Arnold1985}, and listed in their Tables IV and V which of them are compatible with the high-symmetry points of each wallpaper group. Yuan and Fu \cite{YuanFu2020} classified critical points by their local rotation and mirror symmetry. We point out the overlaps with both works where they occur.

This paper connects the two answers case-by-case. For each wallpaper group and each of its high-symmetry points we ask: (i) which coefficients of the local expansion survive the symmetry, starting with the Fermi velocity and the inverse effective-mass tensor; (ii) how many parameters of the lattice (hopping ratios, strain, pressure) must be tuned to make the point degenerate; (iii) into which ordinary Lifshitz transitions the degenerate point splits, and in which order the topology of the Fermi sea changes as $\nu$ increases; and (iv) how a simple tight-binding dispersion realizes it. The general mathematical framework behind these results is developed in a companion paper \cite{moyzem}.

Here we treat the three groups with pure rotational symmetry, $\pIII, \pIV$ and $\pVI$, and two groups with mirror 
lines: $\pIVm$, which introduces the analysis of points on a mirror, and $\pVIm$, which completes the hexagonal family. This set of choices 
is considered as representative based on the classification of \cite{Zemba2025}, where the first three examples are referred to as 
{\it geometric insulators} and the last two, as {\it geometric conductors}. These denominations are given by the absence or presence of a Fermi 
sea boundary capable 
of sustaning the existence of dynamical excitations. A more precise formulation in terms of the dimensionless ratio betwween volume and area of the Fermi sea (isoperimetric ratio) is given in \cite{Zemba2026}. This point of view is mainly kinematical, and leaves aside the complexity generated by possible dynamics. 

The foundations of the theoretical treatment annd scope of this work are to be found in the Effective Field theories for 
fermions in lattice backgrounds \cite{polch,boze}.

\section{Theoretical formulation}\label{sec:method}

\subsection{Site symmetry}

The dispersion relation $E(\bk)$ is periodic under the reciprocal lattice $\Lambda^*$ and invariant under the point group
 $P$ of $\Gamma$. The site symmetry of a point $\bk_0$ is $G_{\bk_0}=\{R\in P:\ R\bk_0-\bk_0\in\Lambda^*\}$, and the
local dispersion $\varepsilon(\bq)=E(\bk_0+\bq)-E(\bk_0)$ is invariant under it \cite{Bradley1972,Dresselhaus2008,Chandrasekaran2020}. For the five groups treated here $G_{\bk_0}$ is one of: a rotation group $C_n$, $n\in\{2,3,4,6\}$ ($\pIII,\pIV,\pVI$); a dihedral group $C_{nv}$, generated by a rotation of order $n$ and $n$ mirror lines (corners of $\pIV$ and $\pVI$); a single mirror $C_{1v}$ (points on a mirror line); or the trivial group $C_1$. Glide reflections have no fixed points and impose no local condition. 

\begin{lemma}\label{lem:monomials}
With $z=q_x+iq_y$, if $\varepsilon$ is invariant under a rotation by $2\pi/n$ then $z^p\zb^{\,r}$ can appear in its Taylor expansion only if $p-r\equiv0\pmod n$.
\end{lemma}
\begin{proof}
The rotation multiplies $z^p\zb^{\,r}$ by $e^{2\pi i(p-r)/n}$.
\end{proof}
A mirror line through $\bk_0$ along $q_x$ adds the condition $\varepsilon(q_x,-q_y)=\varepsilon(q_x,q_y)$: the expansion is even in $q_y$. In complex form, a mirror fixes the phases of the coefficients of $z^p\zb^{\,r}$.

\subsection{Fermi velocity and inverse effective-mass tensor}

Restoring $\hbar$ and writing $\mathbf p=\hbar\bk$, the local expansion reads
\begin{equation}\label{eq:expansion}
\varepsilon(\bq)=\hbar\,\bv\cdot\bq+\frac{\hbar^2}{2}\,\bq\cdot\Minv\bq+(\text{cubic})+(\text{quartic})+\dots,
\end{equation}
where $\bv=\hbar^{-1}\nabla_{\bk}E$ is the Fermi velocity at $\bk_0$ and $\Minv_{ij}=\hbar^{-2}\,\partial^2E/\partial k_i\partial k_j$ is the inverse effective-mass tensor. The site symmetry restricts both: 
\begin{enumerate}
\item[(a)] If $G_{\bk_0}$ contains a rotation, or two independent mirror lines, then $\bv=0$: the point is critical for every value of the parameters. A single mirror only forces the component of $\bv$ perpendicular to it to vanish; on a mirror line a point is not critical by symmetry, but critical points can occur anywhere on it and move along it.
\item[(b)] For $C_n$ and $C_{nv}$ with $n\ge3$, the only quadratic term is $|z|^2=q^2$, so $\Minv=(1/m^*)\,\mathbb 1$ is isotropic and $\varepsilon=\alpha q^2+\dots$ with
\begin{equation}\label{eq:alpha}
\alpha=\frac{\hbar^2}{2m^*}.
\end{equation}
\item[(c)] For $C_2$, $\Minv$ is a general symmetric matrix; with mirrors ($C_{2v}$, and $C_{1v}$ on a mirror line) its principal axes are along and across the mirror lines.
\item[(d)] The first anisotropic term at a $C_n$ point is $\Re(b\,z^n)$, of degree $n$.
\end{enumerate}
The curvature $\alpha$, like every coefficient of Eq.~(\ref{eq:expansion}), is a function of the lattice parameters. It is not the filling: $\nu$ moves the boundary of the sea, while the lattice parameters change the shape of the dispersion.

\subsection{Degenerate points, tunings and splitting}

If $\det\Minv\neq0$ the critical point is ordinary (a minimum, a maximum or a saddle, depending on the signs of the eigenvalues of $\Minv$), and by the Morse lemma the higher coefficients do not change its type \cite{Arnold1985,Milnor1963}. Each ordinary critical point gives a single Lifshitz transition. The point is degenerate when at least one eigenvalue of $\Minv$ vanishes, that is, when the effective mass diverges along at least one direction ($1/m^*=0$); the number of vanishing eigenvalues is the corank. Then the higher coefficients decide the local form, and an arbitrarily small change of the parameters splits the point into two or more ordinary critical points, so that several Lifshitz transitions coincide. The number of ordinary critical points that merge, counted over the complex numbers, is the Milnor number $\mu$ of the degenerate point \cite{Arnold1985}, with $\mu=1$ exactly for an ordinary one; the number that is actually real depends on signs, and we give it in each case.

By (b), at a point with $n\ge3$ the inverse mass tensor vanishes in all directions at once when $\alpha=0$, so a single tuning suffices, the corank is 2, and $\alpha$ measures the distance from the degenerate point. A corank-1 point (effective mass diverging along one direction only) is impossible there. At a $C_2$ point, one tuning makes one eigenvalue of $\Minv$ vanish. 

\subsection{Filling fraction and Fermi sea topology}

The control parameter is the filling fraction $\nu=N/N_c$ \cite{Zemba2025}. At zero temperature the Fermi sea $S(\nu)$ is the set of the $\nu N_c$ lowest states in the Brillouin torus $T=\mathbb{R}^2/\Lambda^*$, so its area is the fraction $\nu$ of the area of $T$; its image in the orbifold is $S(\nu)/G$, with $G$ the point group acting on $T$. As $\nu$ increases, the boundary of the sea (the Fermi line) sweeps the torus, and the topology of $S(\nu)$ changes only when the boundary passes through a critical point of the dispersion: a new component appears at a minimum, two components or two sheets join at a saddle, and a hole closes at a maximum. The values $\nu_c$ at which this happens are the critical fillings. The local analysis of each point determines the order in which these changes occur near it; the values of $\nu_c$ depend on the whole dispersion and are computed in each model. Choosing $\nu$ instead of the chemical potential (equal to the Fermi energy at zero temperature) as the control parameter is equivalent, but it keeps the description in terms of the geometry of momentum space. 
For a discussion of the physical role of the area to volume ratio of the Fermi seas, see \cite{Zemba2026}.

\subsection{Models, units and time reversal}

All models are single-orbital tight-binding dispersions on a lattice of constant $a$ with nearest-neighbor hopping $t_1$. A real hopping between $\mathbf{r}$ and $\mathbf{r}+\mathbf{v}$ contributes $-2t\cos(\bk\cdot\mathbf{v})$. In the formulas we set $a=1$ and $t_1=1$; units are restored by measuring momenta in units of $\hbar/a$, energies in units of $t_1$, and the inverse effective mass in units of $t_1a^2/\hbar^2$ (for the one-dimensional dispersion $-2t_1\cos ka$, $1/m^*=2t_1a^2/\hbar^2$ at the band bottom).

A real hopping term is even in $\bk$. Hence a model with real hoppings always satisfies $E(-\bk)=E(\bk)$ and contains the twofold rotation; this is time-reversal symmetry without spin-orbit coupling, which turns $\pIII$ into $\pVI$ in momentum space \cite{Chandrasekaran2020}. A genuine $\pIII$ dispersion therefore requires broken time-reversal symmetry, which we model by complex hoppings. Mirror lines are removed, when needed, by hopping to a chiral family of neighbors (vectors of length $\sqrt7$ on the triangular lattice, $\sqrt5$ on the square lattice) with an amplitude different from that of the mirror-image family. 

\subsection{Orbifold reading}

In the orbifold $\mathbb{R}^2/\Gamma$ a point with site symmetry $C_n$ is a cone point of order $n$ (cone angle $2\pi/n$), a point with $C_{nv}$ is a corner reflector of order $n$ (corner angle $\pi/n$) where two mirror edges meet, and a point with $C_{1v}$ lies on a mirror edge, which is part of the boundary of the orbifold \cite{Thurston1979,Zemba2025}. Symmetry-related copies of a critical point are a single critical point of the orbifold. Near a cone point of order $n$, a splitting that produces $1+n\,k$ critical points in the Brillouin zone therefore produces $1+k$ in the orbifold: the cone point itself and $k$ ordinary critical points near it. Near a corner of order $n$, critical points on the mirror lines come in groups of $n$ and those off the mirrors in groups of $2n$; each group is a single critical point of the orbifold, on a mirror edge or in the interior. 

\subsection{Topological bookkeeping of the sea in the orbifold}\label{sec:bookkeeping}

Let $h$ be the order of the site symmetry of a critical point, so that its orbit has $|G|/h$ points ($h=1$ for a generic point, $h=2$ on a mirror line or at a twofold cone, $h=n$ at a cone of order $n$, $h=2n$ at a corner of order $n$). Three standard facts organize the topological reading. 
\begin{enumerate}
\item[(i)] On the torus, $\chi\bigl(S(\nu)\bigr)=\sum(-1)^{\lambda}$ over the critical points below the Fermi level, $\lambda$ being the Morse index (0 minimum, 1 saddle, 2 maximum) \cite{Milnor1963}.
\item[(ii)] The orbifold Euler characteristic of the sea is $\chi_{\rm orb}\bigl(S/G\bigr)=\chi(S)/|G|$. Hence an ordinary Lifshitz transition through an orbit with site order $h$ changes it by
\begin{equation}\label{eq:jump}
\Delta\chi_{\rm orb}=\frac{(-1)^{\lambda}}{h}:
\end{equation}
$\pm1$ at a generic point, $\pm\tfrac12$ on a mirror edge or at a twofold cone, $\pm\tfrac1n$ at a cone of order $n$, and $\pm\tfrac1{2n}$ at a corner of order $n$.
\item[(iii)] At a degenerate point all its transitions occur at the same filling, and the total jump is $I/h$, where $I$ is the index of the velocity field $\nabla_{\bk}E$ around the point. $I$ equals $\sum(-1)^\lambda$ over the ordinary critical points into which the point splits, so it does not depend on the side of the tuning: $I=-2$ for the monkey saddle $D_4^-$, $I=+1$ for $X_9$ with a definite quartic and $I=-3$ with an indefinite one, $I=+1$ for the sixfold point with $\mu=13$, $I=\pm1$ for $A_{2m-1}$ and $I=0$ for the fold $A_2$.
\end{enumerate}
Summing all the jumps from $\nu=0$ to $\nu=1$ gives $\chi_{\rm orb}$ of the whole orbifold, which is zero for the 17 groups (Riemann--Hurwitz) \cite{Thurston1979,Zemba2025}.

$\chi_{\rm orb}$ alone does not fix the type of the sea. We also record the number of components of $S/G$, which cone points or corners lie inside the sea, and the Euler characteristic of the underlying space of $S/G$, given by $\chi\bigl(|S/G|\bigr)=|G|^{-1}\sum_{g\in G}\chi\bigl(S\cap\mathrm{Fix}\,g\bigr)$ (Burnside). On the sphere orbifolds of $\pIII,\pIV$ and $\pVI$ this distinguishes disks, annuli and their unions. In the disk orbifolds of p4m and p6m, in all our examples every component of the sea has a disk as underlying space, which does not see the transitions: what changes is $\chi_{\rm orb}$ and which corners are inside the sea. The orbifold, not its underlying space, is the right invariant \cite{Zemba2025}.

In each model below we computed all critical points of the dispersion in the Brillouin zone, their orbits and site orders, the critical fillings $\nu_c$, and, between consecutive critical fillings, $\chi(S)$ both from (i) and directly from the sea on a grid, the components of $S/G$, the singular points inside the sea and $\chi(|S/G|)$ by Burnside. The two determinations of $\chi(S)$ agree in every interval, as do the cone formula and Burnside's formula for the underlying space. 

\section{The group $\pIII$}\label{sec:p3}

\subsection{High-symmetry points}

The orbifold of $\pIII$ is a sphere with three cone points of order 3 (``333'') \cite{Conway1992,Conway2008,Zemba2025}. They are $\Gamma$, $K$ and $K'$, each with site symmetry $C_3$; $K$ and $K'$ are not related by any symmetry. The points $M$ have trivial site symmetry. Chandrasekaran \emph{et al.}\ list $D_4^-$ at $\Gamma$ and $K$ and ``All'' at $M$ \cite{Chandrasekaran2020}. 
The absence of a finite length boundary classifies this orbifold as a geometric insulator \cite{Zemba2025}.

\subsection{Local form and tuning}

At a $C_3$ point, Lemma~\ref{lem:monomials} gives
\begin{equation}\label{eq:c3}
\varepsilon(\bq)=\alpha\,q^2+\Re(b\,z^3)+O(q^4),
\end{equation}
with $\alpha=\hbar^2/2m^*$. For $\alpha\ne0$ the effective mass is finite and isotropic and the point is an extremum, never an ordinary saddle. One tuning, $\alpha=0$ ($m^*\to\infty$ in every direction) with $b\ne0$, gives the cubic $\Re(bz^3)$, which vanishes on three distinct lines: the monkey saddle (elliptic umbilic $D_4^-$, $\mu=4$). No other degenerate point can be reached with one tuning; in particular the cusp and the other corank-1 points are excluded, because the effective mass is the same in every direction and cannot diverge along one direction only. 

Without symmetry the monkey saddle needs three tunings: its universal unfolding is $x^3-3xy^2+t_1(x^2+y^2)+t_2x+t_3y$ \cite{Chandrasekaran2020}, and the threefold rotation forbids $t_2$ and $t_3$. 

\subsection{Splitting}

With $b>0$ (choosing the phase of $z$), $\varepsilon=\alpha q^2+b\,q^3\cos3\theta$. For $\alpha\ne0$ there is an extremum at $\bk_0$ and three saddles at
\begin{equation}\label{eq:c3split}
q_s=\frac{2|\alpha|}{3b},\qquad \varepsilon_s=\frac{4\alpha^3}{27b^2},
\end{equation}
on the directions $\cos3\theta=-\operatorname{sgn}\alpha$. All four critical points are real. The same splitting was obtained in Ref.~\cite{YuanFu2020}. As the filling increases and the Fermi line passes the level $E(\bk_0)$, a small pocket opens around $\bk_0$ (or, for a maximum, a small hole closes); when it passes $E(\bk_0)+\varepsilon_s$, that pocket connects to the rest of the Fermi sea through three necks. The two transitions are separated in level by $|\varepsilon_s|\propto|\alpha|^3$. In the orbifold the three saddles are one point: a single saddle approaches the cone point and merges with it at $\alpha=0$. 

Without mirror lines the phase of $b$ is not fixed by symmetry, so the three saddles lie on directions that depend on the parameters, not on high-symmetry lines.

\subsection{Model}

Take the triangular lattice with real nearest-neighbor hopping $t_1$ and a complex hopping $t_p e^{i\phi}$ to one $C_3$ orbit of the chiral vectors $\mathbf{v}_j$ of length $\sqrt7$ (and $t_pe^{-i\phi}$ to $-\mathbf{v}_j$):
\begin{equation}
E(\bk)=-2t_1\sum_{j=1}^3\cos(\bk\cdot\mathbf{a}_j)-2t_p\sum_{j=1}^3\cos(\bk\cdot\mathbf{v}_j+\phi).
\end{equation}
For $\phi\ne0,\pi$ its symmetry is exactly $C_3$: no twofold rotation, no mirrors. 
The exact expansions give
\begin{align}
\Gamma:\ &\alpha=\tfrac32\,(t_1+7t_p\cos\phi),\qquad |b|\propto t_p\sin\phi,\nonumber\\
K:\ &\alpha=-\tfrac34\,\bigl[t_1+14t_p\cos(\phi+\tfrac{\pi}{3})\bigr],\label{eq:p3model}\\
K':\ &\alpha=-\tfrac34\,\bigl[t_1+14t_p\cos(\phi-\tfrac{\pi}{3})\bigr].\nonumber
\end{align}
Two physical consequences follow. First, the cubic term at $\Gamma$ is proportional to $\sin\phi$: with time-reversal symmetry ($\phi=0$) $\Gamma$ is sixfold and the monkey saddle cannot form there. A monkey saddle at the zone center requires broken time-reversal symmetry. Second, $K$ and $K'$ tune independently: at the tuning point of $K$ the point $K'$ remains an ordinary extremum.

\begin{figure}[t]
\centering
\includegraphics[width=\columnwidth]{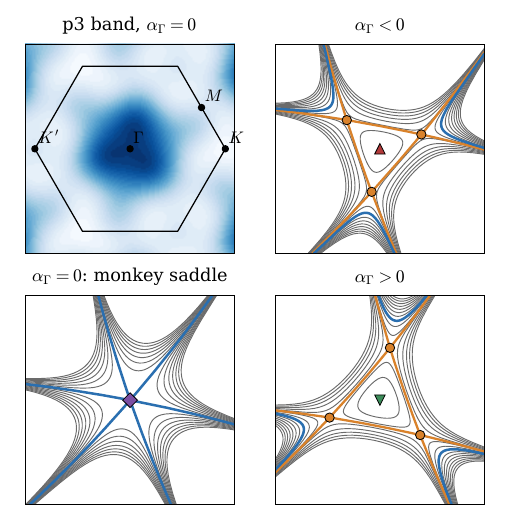}
\caption{$\pIII$ model ($\phi=0.7$). Top left: dispersion in the Brillouin zone with $\Gamma$ tuned ($\alpha_\Gamma=0$); $K$ and $K'$ are inequivalent. Other panels: iso-energy lines near $\Gamma$ for $\alpha_\Gamma<0$ (top right), $\alpha_\Gamma=0$ (bottom left) and $\alpha_\Gamma>0$ (bottom right). Red triangle: maximum; green triangle: minimum; orange dots: saddles; purple diamond: monkey saddle. Blue: line at $E(\Gamma)$; orange lines: lines through the saddles. The saddles are not on high-symmetry directions.}
\label{fig:p3}
\end{figure}

Figure~\ref{fig:p3} shows the splitting at $\Gamma$ for $\phi=0.7$, tuned at $t_p\cos\phi=-t_1/7$. The full dispersion has exactly four critical points near $\Gamma$; the saddles sit at $19.1^\circ$, $139.1^\circ$ and $259.1^\circ$, away from every high-symmetry line, and their positions and levels follow Eq.~(\ref{eq:c3split}) to within 13\% at $|\alpha|=0.04\,t_1$. 

\subsection{Relation to the tables and to materials}

Our result agrees with the entries $D_4^-$ of Ref.~\cite{Chandrasekaran2020} at $\Gamma$ and $K$ and with the threefold analysis of Ref.~\cite{YuanFu2020}. It adds the tuning cost (one parameter) and an explicit model. The need for broken time-reversal symmetry at $\Gamma$ is implicit in the tables of Ref.~\cite{Chandrasekaran2020}, where p3 with time reversal (p3$^*$) appears in the p6 row with ``None'' at $\Gamma$; the model makes it concrete. The monkey saddles of biased bilayer graphene \cite{Shtyk2017} sit at $K$ and $K'$ and are reached by tuning one parameter, the interlayer bias, as the counting above requires. A $K$ point keeps site symmetry $C_3$ even with time-reversal symmetry, since time reversal exchanges $K$ and $K'$. 

\subsection{Topological reading}\label{sec:p3top}

At a cone point of order 3 the monkey saddle is a jump $\Delta\chi_{\rm orb}=-2/3$: one ordinary saddle of the orbifold ($-1$) plus the cone ($+1/3$). Detuning separates the two pieces, and the sign of $\alpha$ fixes their order. 
\begin{itemize}
\item $\alpha<0$ (maximum at the cone): the sea first surrounds the cone, forming an annulus with the cone in its hole; then the hole closes and the cone enters the sea.
\item $\alpha>0$ (minimum at the cone): a disk containing the cone appears as a separate component; then it joins the rest of the sea through the necks.
\end{itemize}
At the tuning the intermediate sea (an annulus around the cone, or two components) is skipped.

Table~\ref{tab:p3seq} gives the complete sequence in the p3 model of Sec.~\ref{sec:p3} for $\alpha_\Gamma=\mp0.1$. The dispersion has 18 critical points in the zone, grouped into seven orbits. The monkey saddle at $\Gamma$ sits close to the bottom of the dispersion: at the tuning it occurs at $\nu_c\simeq0.013$, just above the three global minima, so it decides how the sea is born. On one side the newborn sea is a disk away from the cones that wraps around $\Gamma$ and then swallows it; on the other the sea has, for a short range of fillings, two components, one of them a disk around the cone $\Gamma$. The rest of the sequence is the same on both sides: the cone $K'$ (a minimum) enters as a separate disk, and the cone $K$ (the global maximum) is the last point to be filled, at $\nu=1$, where the sea becomes the whole orbifold $S^2(3,3,3)$. 

\begin{table}[t]
\caption{Sequence of Fermi-sea topologies in the orbifold $S^2(3,3,3)$ for the $\pIII$ model ($\phi=0.7$, $t_1=1$), on the two sides of the monkey saddle at $\Gamma$. Each row is a Lifshitz transition at the critical filling $\nu_c$: type, location (``gen.'' = orbit of three generic points), jump of $\chi_{\rm orb}$ and the sea in the orbifold right after it.}
\label{tab:p3seq}
\centering\footnotesize
\begin{tabular}{@{}llcl@{}}
\toprule
$\nu_c$ & transition & $\Delta\chi_{\rm orb}$ & sea after \\
\midrule
\multicolumn{4}{@{}p{0.96\columnwidth}@{}}{$\alpha_\Gamma=-0.1$}\\
0.000 & min, gen. & $+1$ & disk, no cone \\
0.023 & saddle, gen. & $-1$ & annulus, $\Gamma$ in the hole \\
0.024 & max at $\Gamma$ & $+\tfrac13$ & disk $\ni\Gamma$ \\
0.676 & saddle, gen. & $-1$ & annulus $\ni\Gamma$ \\
0.686 & min at $K'$ & $+\tfrac13$ & annulus $\ni\Gamma$ + disk $\ni K'$ \\
0.820 & saddle, gen. & $-1$ & annulus $\ni\Gamma,K'$ \\
0.952 & max, gen. & $+1$ & disk $\ni\Gamma,K'$ \\
1.000 & max at $K$ & $+\tfrac13$ & whole orbifold \\
\midrule
\multicolumn{4}{@{}p{0.96\columnwidth}@{}}{$\alpha_\Gamma=+0.1$}\\
0.000 & min, gen. & $+1$ & disk, no cone \\
0.002 & min at $\Gamma$ & $+\tfrac13$ & disk + disk $\ni\Gamma$ \\
0.003 & saddle, gen. & $-1$ & disk $\ni\Gamma$ \\
0.680--1 & \multicolumn{3}{p{0.62\columnwidth}}{as for $\alpha_\Gamma=-0.1$ (with $\nu_c=0.680$, 0.731, 0.832, 0.951, 1)}\\
\bottomrule
\end{tabular}
\end{table}

\section{The group $\pIV$}\label{sec:p4}

\subsection{High-symmetry points}

The orbifold of $\pIV$ is a sphere with cone points of orders 4, 4 and 2 (``442'') \cite{Conway1992,Conway2008,Zemba2025}: $\Gamma$ and $M=(\pi,\pi)$ have site symmetry $C_4$, and $X=(\pi,0)$ has $C_2$. Chandrasekaran \emph{et al.}\ list $X_9$ at $\Gamma$ and $M$ and $A_{2n-1}$ at $X$ \cite{Chandrasekaran2020}. 
The absence of a finite length boundary classifies this orbifold as a geometric insulator \cite{Zemba2025}.

\subsection{Fourfold points: local form}

At a $C_4$ point the inverse mass tensor is isotropic, there are no cubic terms, and
\begin{equation}
\varepsilon(\bq)=\alpha\,q^2+A\,q^4+\Re(b\,z^4)+O(q^6).
\end{equation}
One tuning, $\alpha=0$, leaves a quartic form; rotating $z$ so that $b=B>0$ and writing it in Cartesian coordinates,
\begin{equation}\label{eq:x9}
\varepsilon=(A+B)\,\bigl(q_x^4+2c\,q_x^2q_y^2+q_y^4\bigr),\qquad c=\frac{A-3B}{A+B}.
\end{equation}
For $c^2\ne1$ this is the singularity $X_9$, with $\mu=9$, and $c$ is its modulus: different values give inequivalent transitions, except for the identification $c\leftrightarrow(3-c)/(1+c)$, which corresponds to $B\to-B$ \cite{Chandrasekaran2020}. 

\subsection{Two kinds of fourfold transition}

The splitting depends on the sign of $c+1$. In polar form $\varepsilon=\alpha q^2+q^4f(\theta)$ with $f=A+B\cos4\theta$. Critical points away from $\bk_0$ lie on the eight directions $\sin4\theta=0$, at $q^2=-\alpha/2f(\theta)$, which requires $f(\theta)$ and $\alpha$ of opposite signs. Since $f$ takes the values $A\pm B$, and $c>-1$ is equivalent to $|A|>|B|$:
\begin{itemize}
\item $c>-1$ (definite quartic). For $\alpha A<0$ there are nine real critical points: the center, four extrema and four saddles on a fourfold-warped ring. For $\alpha A>0$ the center is the only one.
\item $c<-1$ (indefinite quartic, eight sectors). For either sign of $\alpha$ there are five: the center and four saddles, on the axes for one sign and on the diagonals for the other. This is a generalized monkey saddle; $c=-3$ is $\Re z^4$.
\end{itemize}
This dichotomy agrees with the fourfold analysis of Ref.~\cite{YuanFu2020}, where it is expressed in a different parametrization; the identification with the modulus of $X_9$ is ours. In the first case, as the filling increases the Fermi line crosses three transitions: four pockets appear at the ring extrema, merge through the four saddles into an annulus, and the annulus closes at $\bk_0$. In the second case there are two: a pocket at $\bk_0$ and its connection through four necks. The ring depth scales as $\alpha^2$, and in the first case the extrema--saddle splitting also scales as $\alpha^2$, with ratio fixed by $c$. Without mirror lines ($b$ complex) the axes and diagonals are replaced by directions set by $\arg b$. 

\begin{figure}[t]
\centering
\includegraphics[width=\columnwidth]{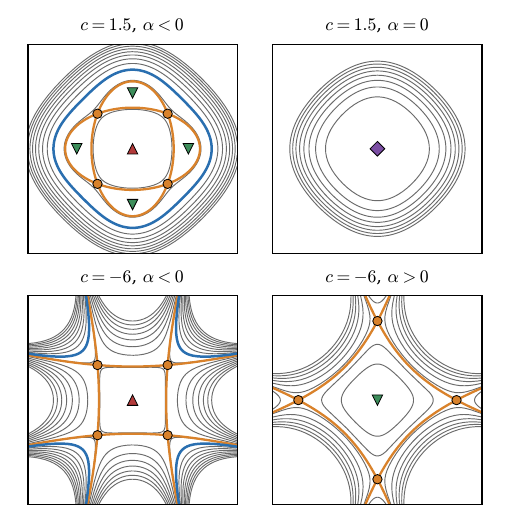}
\caption{Square lattice near $\Gamma$. Top: $c=1.5$ ($t_3=-0.1\,t_1$), detuned and tuned; the detuned dispersion has a fourfold-warped ring with four minima (green) and four saddles (orange) around a maximum (red). Bottom: $c=-6$ ($t_3=0.05\,t_1$) for $\alpha<0$ and $\alpha>0$; four saddles, on the diagonals or on the axes.}
\label{fig:p4}
\end{figure}

\subsection{Model}

Take the square lattice with hoppings $t_1$, $t_2$ (diagonal) and $t_3$ (to $(2,0)$),
\begin{multline}
E=-2t_1(\cos k_x+\cos k_y)-4t_2\cos k_x\cos k_y\\-2t_3(\cos2k_x+\cos2k_y).
\end{multline}
Its symmetry is $\pIVm$; a chiral pair of hoppings to the families $(2,1)$ and $(1,2)$ with different amplitudes reduces it to $\pIV$ and rotates the saddles off the axes (by $1.6^\circ$ in the example we checked). 
At $\Gamma$ the exact expansion gives $\alpha=t_1+2t_2+4t_3$ (that is, $\hbar^2/2m^*$ in units of $t_1a^2$), and on the tuning line $t_1=-2t_2-4t_3$ the modulus is
\begin{equation}
c=\frac{t_2}{2t_3}.
\end{equation}
So the hopping ratio selects the kind of transition: for example $t_3=-0.1\,t_1$ gives $c=1.5$ and $t_3=0.05\,t_1$ gives $c=-6$. In the full dispersion we find nine and five critical points respectively, as predicted (Fig.~\ref{fig:p4}). 
The point $M$ gives the same modulus on its own tuning line, $t_1=2t_2+4t_3$. 

The third-neighbor hopping is necessary. With $t_3=0$ the tuning $t_1=-2t_2$ gives $E-E(\Gamma)=-4t_2(1-\cos k_x)(1-\cos k_y)$, which is constant along the whole lines $k_x=0$ and $k_y=0$: the degenerate point is not isolated and $X_9$ is not reached. 

\subsection{The twofold point $X$}

At $X$ the site symmetry is $C_2$. The inverse mass tensor is a general symmetric matrix and cubic terms are forbidden. One tuning makes one of its eigenvalues vanish (the effective mass diverges along one direction): the dispersion becomes quartic along it and the point is a cusp ($A_3$, three critical points merging); two tunings give $A_5$ and three give $A_7$. 
The fold $A_2$ is impossible at a twofold point: critical points enter or leave it in symmetric pairs. In the square model the cusp occurs at $t_2=2t_3-t_1/2$ (soft direction $k_x$) or $t_2=2t_3+t_1/2$ (soft direction $k_y$), with quartic coefficient $-t_3$ along the soft direction. 
Again $t_3$ is needed: with $t_3=0$ the dispersion is flat along the line through $X$, and the next order vanishes too. Within this three-hopping model $A_5$ at $X$ is therefore not reachable. The splitting of the cusp agrees with the twofold analysis of Ref.~\cite{YuanFu2020}.

\subsection{Relation to the tables and to materials}

The entries $X_9$ at $\Gamma$, $M$ and $A_{2n-1}$ at $X$ agree with Ref.~\cite{Chandrasekaran2020}. The tuning cost (one parameter at $\Gamma$ and $M$) and the two kinds of fourfold transition separated by $c=-1$ are consistent with Ref.~\cite{YuanFu2020}. What we add is the expression of the modulus in terms of hoppings, the need for the third-neighbor hopping, and the reading of both kinds of transition in the orbifold. Ref.~\cite{Chandrasekaran2020} identifies $X_9$ in Sr$_3$Ru$_2$O$_7$ \cite{Efremov2019}. 

\subsection{Topological reading}\label{sec:p4top}

In the orbifold $S^2(4,4,2)$ the two kinds of fourfold transition are distinguished by their total jump, $I/4$. 
\begin{itemize}
\item $c>-1$: $I=+1$, jump $+1/4$. On the side with the warped ring, as $\nu$ increases a disk appears away from the cone (the four ring extrema are one point of the orbifold), becomes an annulus around the cone (the four saddles), and finally the cone enters the sea ($+1/4$). On the other side the cone simply enters, as an ordinary extremum.
\item $c<-1$: $I=-3$, jump $-3/4$, an ordinary saddle of the orbifold ($-1$) plus the cone ($+1/4$). For $\alpha<0$ the sea first surrounds the cone and then fills it; for $\alpha>0$ a disk around the cone appears as a separate component and then joins the rest. This is the same pattern as the monkey saddle at a threefold cone.
\end{itemize}
So the modulus of $X_9$ does not only change the number of critical points: it changes the topological content of the transition, a net gain ($+1/4$) for a definite quartic and a net loss ($-3/4$) for an indefinite one. At the twofold cone $X$, a cusp is a jump of $\mp1/2$ ($I=\mp1$): on one side of the tuning it is the cone alone; on the other it splits into a pair of generic points ($\mp1$) and the cone, whose type has changed ($\pm1/2$).

\begin{table}[t]
\caption{Sequence of Fermi-sea topologies in the orbifold $S^2(4,4,2)$ for the square model ($t_1=1$) near the tuning at $\Gamma$, $\alpha=\mp0.06$. Notation as in Table~\ref{tab:p3seq}; ``gen.'' is an orbit of four generic points.}
\label{tab:p4seq}
\centering\footnotesize
\begin{tabular}{@{}llcl@{}}
\toprule
$\nu_c$ & transition & $\Delta\chi_{\rm orb}$ & sea after \\
\midrule
\multicolumn{4}{@{}p{0.96\columnwidth}@{}}{$c=1.5$ ($t_3=-0.1$), $\alpha=-0.06$}\\
0.000 & min, gen. (ring) & $+1$ & disk, no cone \\
0.014 & saddle, gen. (ring) & $-1$ & annulus, $\Gamma$ in the hole \\
0.043 & max at $\Gamma$ & $+\tfrac14$ & disk $\ni\Gamma$ \\
0.444 & saddle at $X$ & $-\tfrac12$ & disk $\ni\Gamma,X$ \\
1.000 & max at $M$ & $+\tfrac14$ & whole orbifold \\
\multicolumn{4}{@{}p{0.96\columnwidth}@{}}{$c=1.5$, $\alpha=+0.06$: min at $\Gamma$ (0.000), saddle at $X$ (0.471), max at $M$ (1)}\\
\midrule
\multicolumn{4}{@{}p{0.96\columnwidth}@{}}{$c=-6$ ($t_3=0.05$), $\alpha=-0.06$}\\
0.000 & min at $X$ & $+\tfrac12$ & disk $\ni X$ \\
0.301 & saddle, gen. & $-1$ & annulus $\ni X$, $\Gamma$ in a hole \\
0.320 & max at $\Gamma$ & $+\tfrac14$ & disk $\ni\Gamma,X$ \\
1.000 & max at $M$ & $+\tfrac14$ & whole orbifold \\
\multicolumn{4}{@{}p{0.96\columnwidth}@{}}{$c=-6$, $\alpha=+0.06$}\\
0.000 & min at $X$ & $+\tfrac12$ & disk $\ni X$ \\
0.147 & min at $\Gamma$ & $+\tfrac14$ & disk $\ni X$ + disk $\ni\Gamma$ \\
0.187 & saddle, gen. & $-1$ & disk $\ni\Gamma,X$ \\
1.000 & max at $M$ & $+\tfrac14$ & whole orbifold \\
\bottomrule
\end{tabular}
\end{table}

Table~\ref{tab:p4seq} shows both kinds in the square model. With $c=1.5$ the degenerate point is the bottom of the dispersion: at the tuning it occurs at $\nu_c=0$, so it decides how the sea is born, either as a disk containing the cone $\Gamma$ or as a disk away from it that closes around it before $\nu\simeq0.04$. With $c=-6$ the global minimum is at $X$ and the fourfold transition occurs inside the filling range, at $\nu_c\simeq0.237$ at the tuning. In both cases the last point to be filled is the cone $M$, at $\nu=1$. 

\section{The group $\pVI$}\label{sec:p6}

\subsection{High-symmetry points}

The orbifold of p$\pVI$ is a sphere with cone points of orders 6, 3 and 2 (``632'') \cite{Conway1992,Conway2008,Zemba2025}: $\Gamma$ has site symmetry $C_6$, $K$ (one class, containing $K$ and $K'$) has $C_3$, and $M$ (one class of three points) has $C_2$. Chandrasekaran \emph{et al.}\ list ``None'' at $\Gamma$, $D_4^-$ at $K$ and $A_{2n-1}$ at $M$ \cite{Chandrasekaran2020}. 
The absence of a finite length boundary classifies this orbifold as a geometric insulator \cite{Zemba2025}.

\subsection{The sixfold point $\Gamma$}

Lemma~\ref{lem:monomials} with $n=6$ gives
\begin{equation}\label{eq:c6}
\varepsilon(\bq)=\alpha\,q^2+A\,q^4+q^6\bigl[B+C\cos6\theta\bigr]+O(q^7),
\end{equation}
with the phase of $z$ chosen to make the sixth-order anisotropy real. The isotropic quartic term $Aq^4$ comes before any anisotropy. One tuning, $\alpha=0$ (infinite effective mass), leaves $Aq^4+Cq^6\cos6\theta+\dots$, which for $A\ne0$, $C\ne0$ is an isolated degenerate point with $\mu=13$. 
It is not among the singularities tabulated in Ref.~\cite{Chandrasekaran2020}, which is why their tables list ``None''. But it is reached with a single tuning: $\Gamma$ in a sixfold dispersion is not restricted to be an ordinary extremum. If $A$ is tuned too (two tunings), the leading term is the sextic $Bq^6+Cq^6\cos6\theta$, with $\mu=25$. \status{$\mu=25$ exact} Only this last, homogeneous case is considered in Ref.~\cite{YuanFu2020}.

\subsection{Splitting: the warped ring}

For $\alpha A<0$ the dispersion has a ring of near-extremal level at $q_0^2=-\alpha/2A$, of depth $\alpha^2/4A$ below (or above) $E(\Gamma)$. The sixfold term breaks the ring into six extrema and six saddles at alternating angles $30^\circ$ apart, split in level by $2|C|q_0^6\propto|\alpha|^3$. Together with $\Gamma$ these are $1+6+6=13$ real critical points: all of $\mu$ is real. For $\alpha A>0$ $\Gamma$ is the only one. 

\begin{figure}[t]
\centering
\includegraphics[width=\columnwidth]{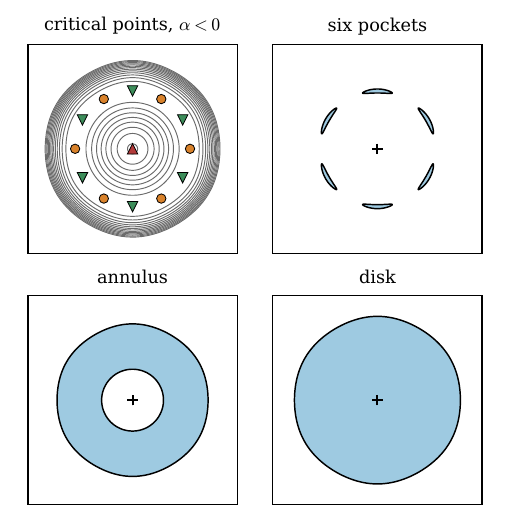}
\caption{Triangular lattice near $\Gamma$ at $t_2=-t_1/3-0.03\,t_1$. Top left: the thirteen critical points (red: maximum at $\Gamma$; green: six minima; orange: six saddles) with iso-energy lines. Other panels: the Fermi sea (shaded) for a filling with the Fermi level between the minima and the saddles (top right), between the saddles and $E(\Gamma)$ (bottom left), and above $E(\Gamma)$ (bottom right).}
\label{fig:p6seas}
\end{figure}

As the filling increases (Fig.~\ref{fig:p6seas}), with $A>0$, $\alpha<0$: six small pockets appear at the ring minima; at the saddle level they merge into an annulus around $\Gamma$; at $E(\Gamma)$ the hole in the annulus closes and the sea becomes a disk. These are three Lifshitz transitions, two of them separated only by $\propto|\alpha|^3$. In the orbifold, the six pockets are one pocket away from the cone point, the annulus is a sea surrounding the cone point, and the last transition puts the cone point inside the sea.

\begin{figure*}[t]
\centering
\includegraphics[width=0.85\textwidth]{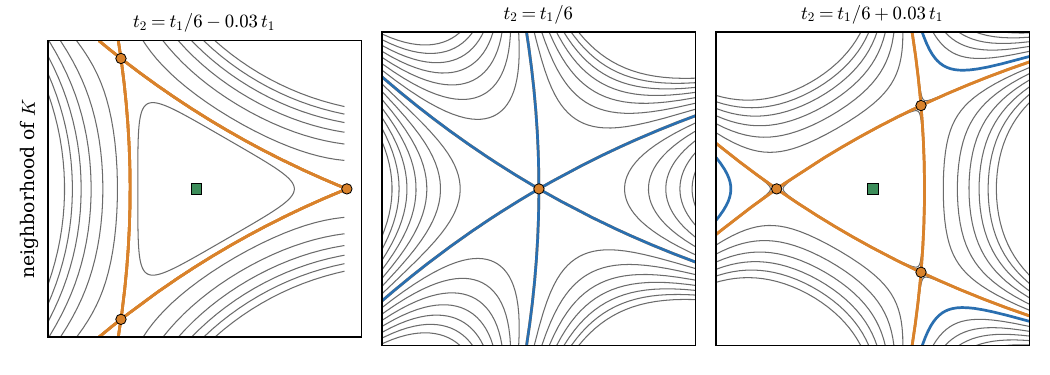}\\[4pt]
\includegraphics[width=0.85\textwidth]{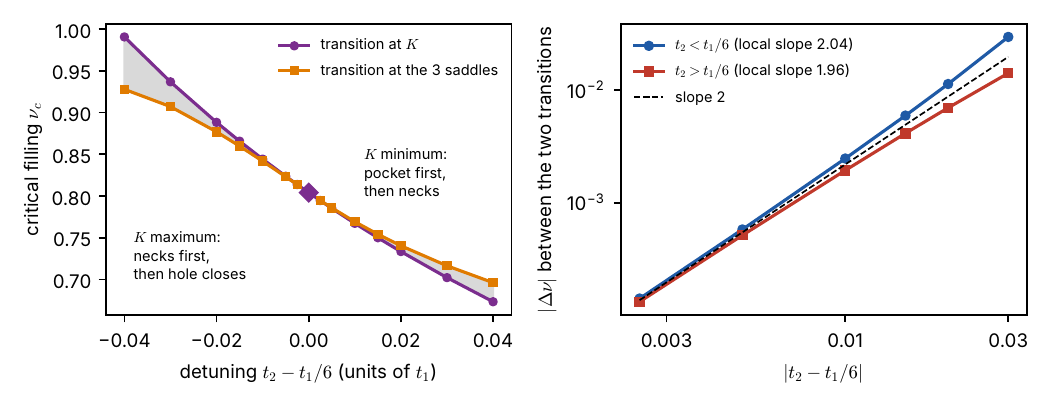}
\caption{Triangular lattice near $K$ ($t_3=0$). Top: iso-energy lines for $t_2=t_1/6-0.03\,t_1$, $t_1/6$ (monkey saddle) and $t_1/6+0.03\,t_1$. Bottom left: critical fillings $\nu_c$ of the two Lifshitz transitions as functions of the detuning (full dispersion, one state per cell); the shaded band is the intermediate sea, and the diamond the monkey saddle at $\nu_c\simeq0.804$. Bottom right: their separation in filling, $|\Delta\nu|\propto(t_2-t_1/6)^2$.}
\label{fig:K}
\end{figure*}

\subsection{Model at $\Gamma$}

\begin{figure}[t]
\centering
\includegraphics[width=0.85\columnwidth]{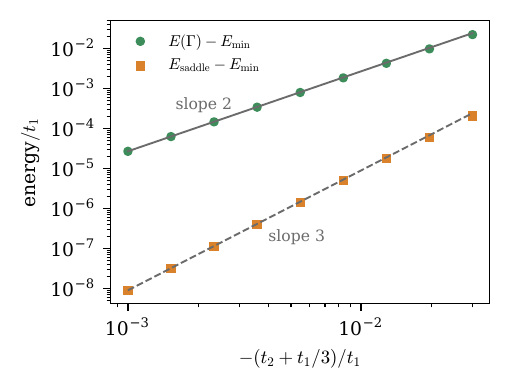}
\caption{Depth of the ring and splitting between its saddles and minima, full dispersion (symbols) against the local form (lines), as functions of the detuning from $t_2=-t_1/3$.}
\label{fig:p6scaling}
\end{figure}

On the triangular lattice with $t_1$, $t_2$, $t_3$ [Eq.~(\ref{eq:trimodel}) below], the exact expansion at $\Gamma$ gives
\begin{align}
\alpha&=\tfrac32\,(t_1+3t_2+4t_3),\nonumber\\
A&=-\tfrac{3}{32}\,(t_1+9t_2+16t_3),\\
C&=\tfrac{1}{3840}\,(t_1-27t_2+64t_3).\nonumber
\end{align}
With $t_3=0$ the tuning is $t_2=-t_1/3$, where $A=3t_1/16$ and $C=t_1/384$. For $t_2<-t_1/3$ the full dispersion has exactly thirteen critical points near $\Gamma$: a maximum at $\Gamma$, six saddles on the $\Gamma K$ directions and six minima on the $\Gamma M$ directions. Their ring depth and splitting follow $\alpha^2/4A$ and $2C(\alpha/2A)^3$ to within 0.3\% and 0.6\% at $t_2+t_1/3=-10^{-3}t_1$ (Fig.~\ref{fig:p6scaling}). 
A chiral hopping ($\pVI$ without mirrors) rotates the ring extrema and saddles off these directions, by $0.6^\circ$ in the example we checked. 

The form~(\ref{eq:c6}) with $\alpha<0$ is the ``Mexican hat'' dispersion with a $k^6\cos6\varphi$ term found in monolayer gallium chalcogenides \cite{Zolyomi2013}. In the present language it is the detuned side of the sixfold degenerate point. 

\subsection{The points $K$ and $M$}\label{sec:p6K}

At $K$ the site symmetry is $C_3$, and everything in Sec.~\ref{sec:p3} applies: one tuning gives a monkey saddle that splits into an extremum and three saddles. In p6 the twofold rotation maps $K$ to $K'$, so both tune together. In the triangular lattice
\begin{multline}
E=-2\sum_{j=1}^{3}\bigl[t_1\cos(\bk\cdot\mathbf{a}_j)+t_2\cos(\bk\cdot\mathbf{b}_j)\\+t_3\cos(2\bk\cdot\mathbf{a}_j)\bigr]\label{eq:trimodel}
\end{multline}
($\mathbf{b}_j$ the second-neighbor vectors) the expansion at $K$ gives $\alpha=-\tfrac34(t_1-6t_2+4t_3)$ and a cubic coefficient proportional to $t_1-8t_3$, so the monkey saddle occurs at $t_2=t_1/6$ for $t_3=0$, as found in Ref.~\cite{Classen2025}. 
The full dispersion confirms the four critical points (Fig.~\ref{fig:K}, top). 

In terms of the filling, the two transitions occur at the critical fillings shown in Fig.~\ref{fig:K} (bottom). For $t_2<t_1/6$, $K$ is a maximum: as $\nu$ increases the sea first connects through the three necks at the saddles and then the hole around $K$ closes. For $t_2>t_1/6$, $K$ is a minimum: a pocket first opens at $K$ and then joins the rest of the sea through the necks. At the tuning both happen at once, at $\nu_c\simeq0.804$ for this model (one state per cell). 
While the two transitions are separated in level by $|\varepsilon_s|\propto|\alpha|^3$, Eq.~(\ref{eq:c3split}), their separation in filling scales as $\alpha^2$: the states filled between them are, to leading order, those inside the triangle of saddles, whose linear size is $q_s\propto|\alpha|$; states elsewhere in the zone with levels in the same window contribute only at order $|\alpha|^3$. 
The fitted exponents are $2.04$ and $1.96$ on the two sides for $|t_2-t_1/6|\le0.005\,t_1$. 

\begin{figure}[t]
\centering
\includegraphics[width=\columnwidth]{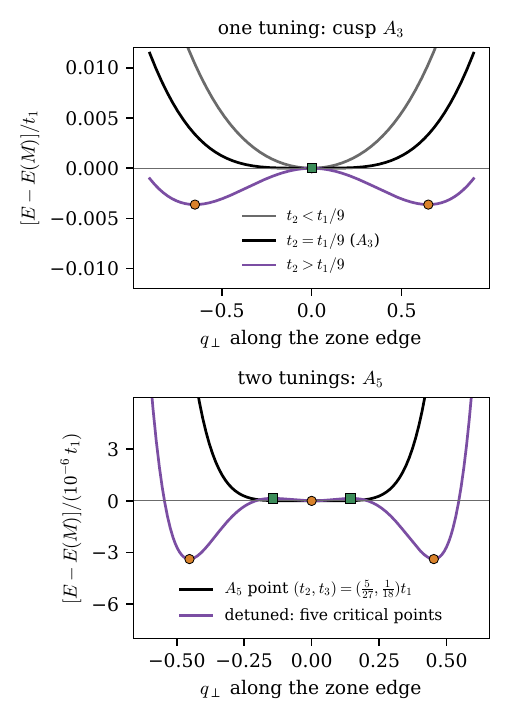}
\caption{Triangular lattice, dispersion along the zone edge through $M$. Top: one tuning, the cusp at $t_2=t_1/9$; for $t_2>t_1/9$, $M$ is a maximum and two saddles move away. Bottom: two tunings, the $A_5$ point and a small detuning with five critical points.}
\label{fig:M}
\end{figure}

At $M$ the site symmetry is $C_2$: one tuning makes one eigenvalue of the inverse mass tensor vanish, so the dispersion is quartic along one direction and the point is a cusp ($A_3$); two tunings give $A_5$. In the triangular lattice the cusp with soft direction along the zone edge occurs at $t_2=t_1/9+4t_3/3$; for $t_2>t_1/9$ ($t_3=0$) $M$ becomes a maximum and two saddles move along the zone edge toward $K$ and $K'$, at a level $243(t_2-t_1/9)^2/t_1$ below $E(M)$. $A_5$ occurs at $(t_2,t_3)=(5t_1/27,\,t_1/18)$ (Fig.~\ref{fig:M}). 
Making both eigenvalues of the inverse mass tensor vanish at $M$ in this model gives, instead of $X_9$, a dispersion that is flat along the lines through $M$ (at $t_2=t_1/3$, $t_3=t_1/6$). 

\subsection{Relation to the tables and to materials}

The entries $D_4^-$ at $K$ and $A_{2n-1}$ at $M$ agree with Ref.~\cite{Chandrasekaran2020}. At $\Gamma$, ``None'' is correct for their catalogue but should not be read as ``no transition'': one tuning produces the thirteen-point warped ring. A minor point: the legend of Table IV of Ref.~\cite{Chandrasekaran2020} gives the sixfold rotation angle as $\pi/6$; it is $\pi/3$. 

\subsection{Topological reading}\label{sec:p6top}

The orbifold is $S^2(6,3,2)$. The sixfold point is a jump $\Delta\chi_{\rm orb}=+1/6$ ($I=+1$). On the side of the warped ring it splits into three transitions: a disk away from the cone (the six ring minima are one point of the orbifold, $+1$), an annulus around the cone (the six saddles, $-1$), and the entry of the cone ($+1/6$). On the other side the cone enters directly. The monkey saddle at the cone $K$ is a jump $-2/3$ with the two orderings of Sec.~\ref{sec:p3top}, and the cusp at the cone $M$ a jump $-1/2$ as at $X$ of $\pIV$. 

\begin{table}[t]
\caption{Sequence of Fermi-sea topologies in the orbifold $S^2(6,3,2)$ for the triangular model ($t_1=1$, $t_3=0$) near each of the three tunings. ``gen.'' is an orbit of six generic points.}
\label{tab:p6seq}
\centering\footnotesize
\begin{tabular}{@{}llcl@{}}
\toprule
$\nu_c$ & transition & $\Delta\chi_{\rm orb}$ & sea after \\
\midrule
\multicolumn{4}{@{}p{0.96\columnwidth}@{}}{$\Gamma$: $t_2=-1/3-0.03$ (warped ring)}\\
0.000 & min, gen. & $+1$ & disk, no cone \\
0.003 & saddle, gen. & $-1$ & annulus, $\Gamma$ in the hole \\
0.047 & max at $\Gamma$ & $+\tfrac16$ & disk $\ni\Gamma$ \\
0.651 & saddle at $M$ & $-\tfrac12$ & disk $\ni\Gamma,M$ \\
1.000 & max at $K$ & $+\tfrac13$ & whole orbifold \\
\multicolumn{4}{@{}p{0.96\columnwidth}@{}}{$\Gamma$: $t_2=-1/3+0.03$: min at $\Gamma$ (0), saddle at $M$ (0.659), max at $K$ (1)}\\
\midrule
\multicolumn{4}{@{}p{0.96\columnwidth}@{}}{$K$: $t_2=1/6-0.03$ ($K$ maximum)}\\
0.000 & min at $\Gamma$ & $+\tfrac16$ & disk $\ni\Gamma$ \\
0.907 & saddle, gen. & $-1$ & annulus $\ni\Gamma$, $K$ in a hole \\
0.937 & max at $K$ & $+\tfrac13$ & disk $\ni\Gamma,K$ \\
1.000 & max at $M$ & $+\tfrac12$ & whole orbifold \\
\multicolumn{4}{@{}p{0.96\columnwidth}@{}}{$K$: $t_2=1/6+0.03$ ($K$ minimum)}\\
0.000 & min at $\Gamma$ & $+\tfrac16$ & disk $\ni\Gamma$ \\
0.702 & min at $K$ & $+\tfrac13$ & disk $\ni\Gamma$ + disk $\ni K$ \\
0.717 & saddle, gen. & $-1$ & disk $\ni\Gamma,K$ \\
1.000 & max at $M$ & $+\tfrac12$ & whole orbifold \\
\midrule
\multicolumn{4}{@{}p{0.96\columnwidth}@{}}{$M$: $t_2=1/9-0.01$: min at $\Gamma$ (0), saddle at $M$ (0.872), max at $K$ (1)}\\
\multicolumn{4}{@{}p{0.96\columnwidth}@{}}{$M$: $t_2=1/9+0.01$}\\
0.000 & min at $\Gamma$ & $+\tfrac16$ & disk $\ni\Gamma$ \\
0.932 & saddle, gen. & $-1$ & annulus $\ni\Gamma$, $M$ in a hole \\
0.977 & max at $M$ & $+\tfrac12$ & disk $\ni\Gamma,M$ \\
1.000 & max at $K$ & $+\tfrac13$ & whole orbifold \\
\bottomrule
\end{tabular}
\end{table}

Table~\ref{tab:p6seq} lists the sequences. In this model the three tunings act at very different fillings: the sixfold point is the bottom of the dispersion ($\nu_c=0$ at the tuning), so it decides whether the sea is born as a disk containing the cone $\Gamma$ or as a disk that closes around it before $\nu\simeq0.05$; the monkey saddle at $K$ occurs at $\nu_c\simeq0.804$ and the cusp at $M$ at $\nu_c\simeq0.912$ ($A_5$: $\nu_c\simeq0.955$). The cone point that is filled last, at $\nu=1$, is $K$ or $M$ depending on the hoppings. 

\section{The group $\pIVm$}\label{sec:p4m}

\begin{figure*}[t]
\centering
\includegraphics[width=0.8\textwidth]{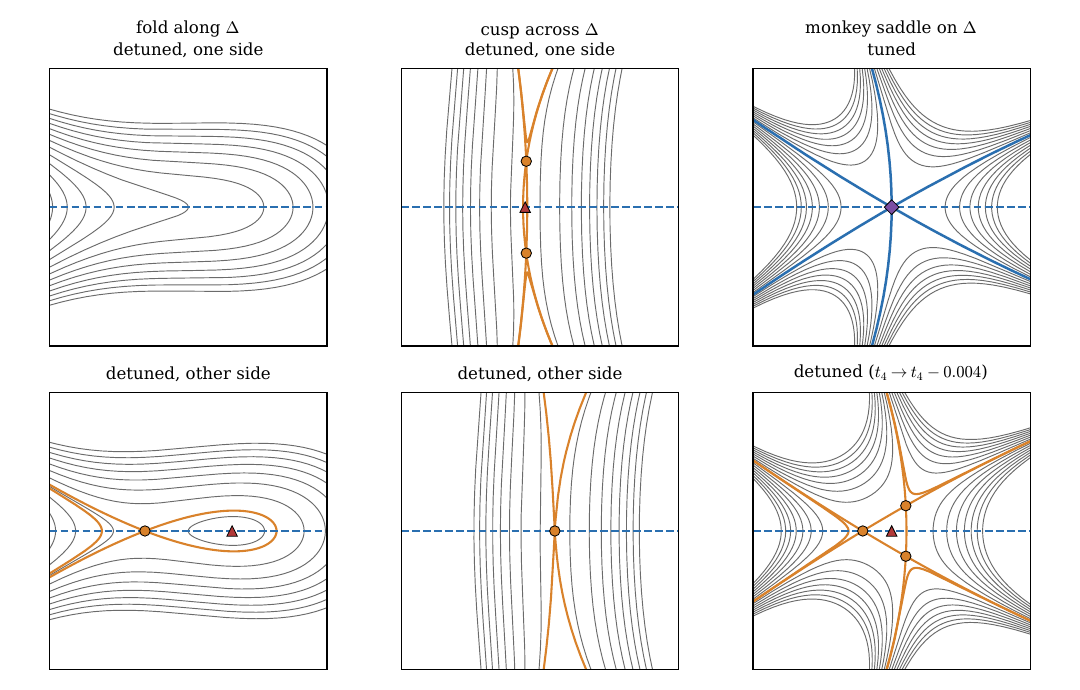}
\caption{Transitions on the mirror line $\Delta$ (dashed, horizontal) in the square model with $t_3=-t_1/4$. Left: fold at $\cos k_0\simeq-0.2$, detuned by $\mp0.003\,t_1$ in $t_2$: no critical point, or a saddle (orange) and a maximum (red) on the line. Center: cusp across the line at $\cos k_0\simeq-0.8$: a maximum on the line with two saddles off it, or a single saddle. Right: the monkey saddle at $k_0=2\pi/3$, tuned (top) and detuned in $t_4$ (bottom), with three saddles and a maximum.}
\label{fig:p4mlines}
\end{figure*}

\subsection{High-symmetry points and lines}

\begin{figure}[t]
\centering
\includegraphics[width=\columnwidth]{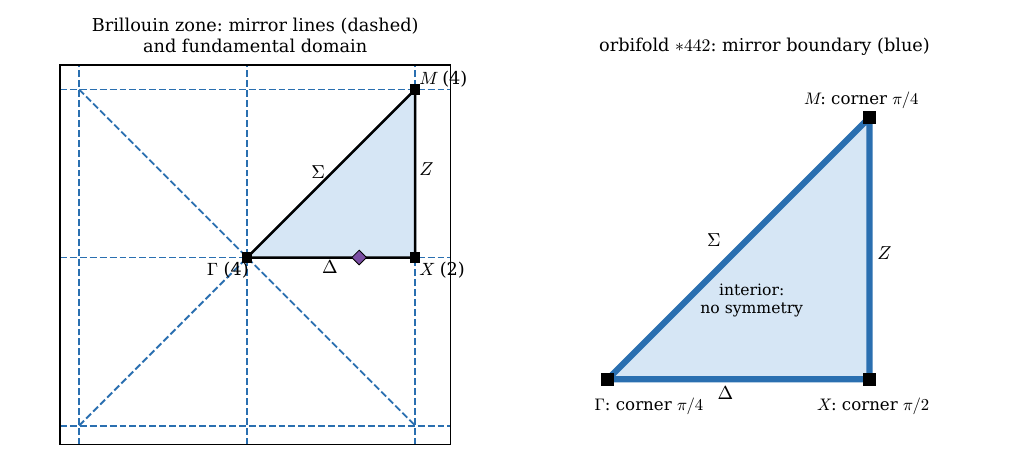}
\caption{p4m. Left: mirror lines in the Brillouin zone and the fundamental domain $\Gamma XM$; the diamond marks the monkey saddle of Sec.~\ref{sec:p4mD4}. Right: the orbifold, a triangle with mirror boundary and corner reflectors at $\Gamma$, $X$, $M$.}
\label{fig:p4morb}
\end{figure}

The symmetry group $\pIVm$ adds to $\pIV$ the mirror lines $k_x=0$, $k_y=0$, $k_x=\pm k_y$ and their translates. Its orbifold is a disk (the triangle $\Gamma XM$) whose whole boundary is a mirror, with corner reflectors of orders 4, 2 and 4 at $\Gamma$, $X$ and $M$ (``$*442$'') \cite{Conway1992,Conway2008,Zemba2025} (Fig.~\ref{fig:p4morb}). The site symmetries are $C_{4v}$ at $\Gamma$ and $M$, $C_{2v}$ at $X$, a single mirror ($C_{1v}$) on the three edges $\Delta=\Gamma X$, $Z=XM$ and $\Sigma=\Gamma M$, and none in the interior. Chandrasekaran \emph{et al.}\ list $X_9$ at $\Gamma$ and $M$ and $A_{2n-1}$ at $X$, as for $\pIV$; their tables do not treat the mirror lines \cite{Chandrasekaran2020}. 
Interior points have no symmetry and are not analyzed: there the generic catastrophe theory applies unchanged.
The presence of a finite length boundary classifies this orbifold as a geometric conductor \cite{Zemba2025}.

\subsection{The corners $\Gamma$, $M$ and $X$}

The rotational analysis of Sec.~\ref{sec:p4} applies without change; the mirrors only fix the phase of $b$. Its effect is geometric: every critical point produced by the splitting lies on a mirror line. At $\Gamma$ with $c>-1$ the four extrema of the warped ring sit on the axes ($\Delta$) and the four saddles on the diagonals ($\Sigma$); with $c<-1$ the four saddles sit on one family or the other according to the sign of $\alpha$ (Fig.~\ref{fig:p4}, which is computed with the $\pIVm$ model). 
In the orbifold the corner $\Gamma$ therefore emits its critical points into the two mirror edges that meet there: one on $\Delta$ and one on $\Sigma$, or one on a single edge.

At $X$ ($C_{2v}$) the principal axes of the inverse mass tensor are the two mirror lines through $X$, so the soft direction of a cusp is one of them, and the two saddles it emits travel along that line ($\Delta$ or $Z$). Making both eigenvalues vanish at $X$ costs two tunings; in the square lattice this needs the hopping $t_4$ to $(3,0)$, and occurs at $t_4=-t_1/9$, $t_2=2t_3$, where the point is $X_9$ with an indefinite quartic. 

\subsection{Points on a mirror line: what changes}\label{sec:mirror}

Take coordinates $x$ along the mirror line and $y$ across it. The dispersion is even in $y$, $\varepsilon=\sum c_{i,2j}\,x^iy^{2j}$, which has three consequences. 
\begin{enumerate}
\item A point on the line is not critical by symmetry: only the component of the Fermi velocity across the line vanishes. But critical points on the line are generic, because $\partial_x\varepsilon=0$ is a single equation for the single position $x$. They move along the line as the parameters change.
\item The mixed component of the inverse mass tensor vanishes, so its principal axes are along and across the line.
\item Odd powers of $y$ are absent, which forbids $E_7$ and $E_8$, although Ref.~\cite{Chandrasekaran2020} lists ``All'' on mirrors. Reason: these classes have a cubic part that is a perfect cube, which on a mirror must be $x^3$; then $\varepsilon=x^3+h(x,y^2)$, and computing $\mu$ as an intersection multiplicity gives $\mu=6$ ($E_6$) if a $y^4$ term is present and $\mu\ge10$ otherwise, never 7 or 8. 
\end{enumerate}
Counting conditions on the coefficients, with the position along the line free, gives the tuning cost of each degenerate point on a mirror line (Table~\ref{tab:mirror}). Each entry was checked by computing $\mu$ exactly for random even germs satisfying exactly those conditions. 
The rows of the $A$ series agree with Table II of Ref.~\cite{YuanFu2020}; the costs of the $D$ and $E$ series and the exclusion of $E_7$, $E_8$ are, to our knowledge, new.

\begin{table}[t]
\caption{Tuning cost of degenerate points on a mirror line, against the cost without symmetry ($\mu-1$). ``Along'' and ``across'' give the soft direction (the direction of infinite effective mass) relative to the line.}
\label{tab:mirror}
\centering\footnotesize
\begin{tabular}{@{}llcc@{}}
\toprule
Point & Soft direction & On a mirror & No symmetry \\
\midrule
fold $A_2$ & along & 1 & 1 \\
cusp $A_3$ & across & 1 & 2 \\
cusp $A_3$ & along & 2 & 2 \\
$A_5$ & across & 2 & 4 \\
$A_k$ & along & $k-1$ & $k-1$ \\
$A_{2m-1}$ & across & $m-1$ & $2m-2$ \\
$D_4^{\pm}$ & both & 2 & 3 \\
$D_k$ & both & $k-2$ & $k-1$ \\
$E_6$ & both & 3 & 5 \\
$E_7$, $E_8$ & --- & impossible & 6, 7 \\
\bottomrule
\end{tabular}
\end{table}

The pattern is simple: a mirror does not help transitions that happen along it, makes every point with both directions soft at least one tuning cheaper ($E_6$ two), and halves the cost of the odd cusps with the soft direction across it. The last case is the twofold-point mechanism of Sec.~\ref{sec:p4} acting in one direction.

\subsection{One tuning on a mirror line}

\emph{Fold along the line.} The eigenvalue of the inverse mass tensor along the line vanishes: an extremum and a saddle on the line approach each other along it and annihilate. As the filling increases, the Fermi sea near the line either has two ordinary transitions close together or none. In the orbifold the line is the boundary, so the pocket that forms at the extremum is a half-disk attached to the mirror edge, and the saddle is where it joins the rest of the sea. 

\emph{Cusp across the line.} The eigenvalue across the line vanishes at a critical point on it. On one side of the tuning, the point on the line is the only critical point; on the other, it changes type and emits a pair of critical points off the line, mirror images of each other. In the orbifold, a boundary critical point emits one interior critical point. 

\subsection{Two tunings: a monkey saddle on a mirror line}\label{sec:p4mD4}

Making both eigenvalues of the inverse mass tensor vanish at a point of the line gives $D_4^\pm$, at a cost of two tunings instead of three. The cubic part is $c_{30}x^3+c_{12}xy^2$ (the terms $x^2y$, $y^3$ are forbidden), which is the monkey saddle $D_4^-$ when $c_{12}/c_{30}<0$ and $D_4^+$ otherwise. \status{PROVEN}

The monkey saddle on a mirror line splits differently from the one at a threefold point. Shifting the origin along the line, the symmetric deformations of $x^3-3xy^2$ are $F=x^3-3xy^2+c\,y^2+t\,x$. Its critical points are $x^2=-t/3$ on the line, real for $t<0$, and $x=c/3$, $y^2=c^2/9+t/3$ off the line, real for $t>-c^2/3$. So the point splits into two saddles on the line, two saddles off it, or, in the thin region $-c^2/3<t<0$, three saddles and an extremum. 

\subsection{Model}

On the lines of the square model with $t_1$, $t_2$, $t_3$ the dispersion contains only the harmonics $\cos k$ and $\cos2k$; for example on $\Delta$, $E(k,0)=a\cos k+b\cos2k+\mathrm{const}$, whose only interior critical point $\cos k=-a/4b$ never degenerates except at the endpoints $\Gamma$ and $X$. A fold inside a mirror line therefore needs the next harmonic; we add the hopping $t_4$ to $(3,0)$, which keeps the symmetry $\pIVm$. 

\begin{figure}[t]
\centering
\includegraphics[width=0.85\columnwidth]{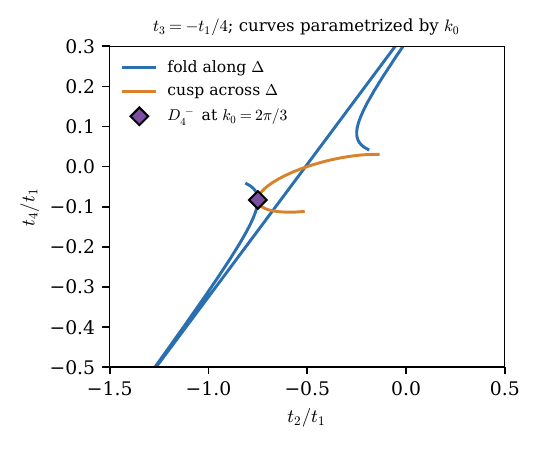}
\caption{Square lattice with $t_3=-t_1/4$: tunings for a fold along $\Delta$ (blue) and a cusp across $\Delta$ (orange), parametrized by the position $k_0$. They cross at the monkey saddle (diamond).}
\label{fig:p4mplane}
\end{figure}

With $t_3=-t_1/4$ fixed, Fig.~\ref{fig:p4mplane} shows the curves in the $(t_2,t_4)$ plane where a fold and a cusp across $\Delta$ occur; each point of a curve corresponds to a different position $k_0$ on the line. The two curves cross where both eigenvalues vanish: at $k_0=2\pi/3$, $(t_2,t_3,t_4)=(-\tfrac34,-\tfrac14,-\tfrac1{12})\,t_1$, the cubic part of the dispersion is exactly proportional to $x^3-3xy^2$. 
A monkey saddle, usually associated with threefold points, appears here on a mirror line of a square lattice.

In the full dispersion (Fig.~\ref{fig:p4mlines}) the fold produces two critical points on $\Delta$ (a saddle and a maximum) on one side of the tuning and none on the other; the cusp across $\Delta$ turns a saddle on the line into a maximum plus two saddles off the line; and the monkey saddle, detuned in $t_2$ and $t_4$, gives two saddles on the line, two off it, or three saddles and a maximum, depending on the direction of detuning. 

\subsection{Relation to the tables}

At the corners our results coincide with those for $\pIV$ and agree with Ref.~\cite{Chandrasekaran2020}. On the mirror lines the ``All'' entries of Ref.~\cite{Chandrasekaran2020} overstate the possibilities: $E_7$ and $E_8$ are excluded, and the remaining classes have the costs of Table~\ref{tab:mirror}, which differ from class to class and from the symmetry-free case.

\subsection{Topological reading}\label{sec:p4mtop}

In the orbifold $*442$ every jump is half the corresponding one in $S^2(4,4,2)$, because the mirrors double $|G|$: a corner of order 4 contributes $\pm1/8$, the corner $X$ $\pm1/4$, a point on a mirror edge $\pm1/2$ and an interior point $\pm1$. The sequences at the corners are those of Table~\ref{tab:p4seq}, read differently. On the side of the warped ring ($c=1.5$, $\alpha<0$) the four ring minima lie on the edge $\Delta$ and are one boundary point of the orbifold: the sea is born as a half-disk attached to the edge $\Delta$ ($+1/2$); the saddles lie on $\Sigma$ ($-1/2$) and turn it into a strip that crosses from $\Delta$ to $\Sigma$ and cuts off the corner $\Gamma$; then the corner enters ($+1/8$). With $c=-6$ the four saddles are one point on a mirror edge, and the transition is a boundary point followed by the corner, or the reverse. In all cases the underlying space of each component is a disk, and only $\chi_{\rm orb}$ and the set of corners inside the sea record the changes. 

On a mirror edge the monkey saddle is a jump $I/2=-1$ located on the boundary of the orbifold, and its three ways of splitting (Sec.~\ref{sec:p4mD4}) are three different topological sequences. In the square model with the monkey saddle on $\Delta$ (at the tuning $\nu_c\simeq0.165$), detuned in $t_2$ by $-0.01$: a single interior saddle of the orbifold ($-1$, the pair of saddles off the line); detuned by $+0.01$: two boundary saddles on $\Delta$, not related by symmetry, at different fillings ($-1/2$ at $\nu_c=0.158$ and $-1/2$ at $0.183$); detuned in $t_4$ by $+0.004$: a boundary pocket on $\Delta$ ($+1/2$) followed by an interior saddle ($-1$) and a boundary saddle ($-1/2$) at $\nu_c\simeq0.143$--$0.144$. All three add up to $-1$. 

\begin{figure*}[t]
\centering
\includegraphics[width=0.8\textwidth]{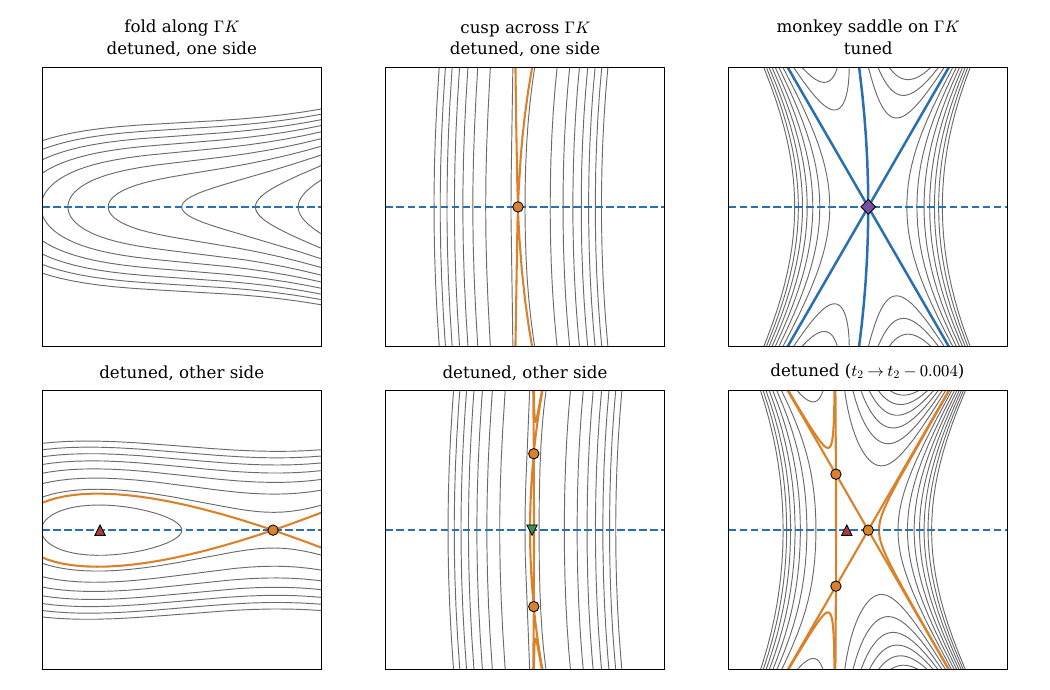}
\caption{Transitions on the mirror line $\Gamma K$ (dashed, horizontal) of the triangular lattice with $t_3=t_1/2$ and the $\sqrt7$ shell $t_7$. Left: fold at $k_0\simeq3.0$ ($t_2\simeq0.392\,t_1$, $t_7\simeq0.033\,t_1$), detuned by $\mp0.003\,t_1$ in $t_2$: no critical point, or a maximum (red) and a saddle (orange) on the line. Center: cusp across the line at $k_0\simeq3.0$ ($t_2\simeq0.607\,t_1$, $t_7\simeq0.171\,t_1$): a single saddle, or a minimum on the line with two saddles off it. Right: the monkey saddle at $k_0=2\pi/3$, tuned (top) and detuned (bottom, enlarged), with three saddles and a maximum.}
\label{fig:p6mlines}
\end{figure*}

\section{The group $\pVIm$}\label{sec:p6m}

\subsection{High-symmetry points and lines}

\begin{figure}[!htb]
\centering
\includegraphics[width=\columnwidth]{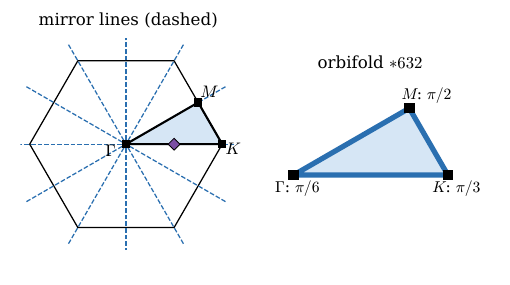}
\caption{$\pVIm$. Left: mirror lines in the Brillouin zone and the fundamental domain $\Gamma KM$; the diamond marks the monkey saddle of Sec.~\ref{sec:p6mline}. Right: the orbifold, a triangle with mirror boundary and corner reflectors at $\Gamma$, $K$, $M$.}
\label{fig:p6morb}
\end{figure}

The symmetry group $\pVIm$ adds to $\pVI$ the mirror lines through $\Gamma$ along the $\Gamma K$ and $\Gamma M$ directions. Its orbifold is the triangle $\Gamma KM$ with mirror boundary and corner reflectors of orders 6, 3 and 2 (``$*632$'') \cite{Conway1992,Conway2008,Zemba2025} (Fig.~\ref{fig:p6morb}). The site symmetries are $C_{6v}$ at $\Gamma$, $C_{3v}$ at $K$, $C_{2v}$ at $M$, a single mirror on the edges $\Gamma K$, $\Gamma M$ and $KM$, and none in the interior. Chandrasekaran \emph{et al.}\ list ``None'' at $\Gamma$, $D_4^-$ at $K$ and $A_{2n-1}$ at $M$ \cite{Chandrasekaran2020}. 
The triangular lattice with real hoppings $t_1$, $t_2$, $t_3$ already has symmetry p6m, so all its results in Sec.~\ref{sec:p6} hold here.
The presence of a finite length boundary classifies this orbifold as a geometric conductor \cite{Zemba2025}.

\subsection{The corners}

The mirrors fix the directions in which the corners split, so every critical point produced lies on a mirror edge of the orbifold. 
At $\Gamma$ (one tuning, $\mu=13$) the six saddles of the warped ring lie on the $\Gamma K$ lines and the six minima on the $\Gamma M$ lines: the corner $\Gamma$ emits one saddle into the edge $\Gamma K$ and one minimum into the edge $\Gamma M$. At $K$ the three saddles of the monkey saddle lie on the $KM$ lines for $t_2<t_1/6$ and on the $K\Gamma$ lines for $t_2>t_1/6$, so they leave the corner $K$ along one edge or the other. At $M$ the two saddles emitted by the cusp at $t_2=t_1/9$ move along the zone edge, which is the mirror edge $KM$; on the second cusp line, $t_2=t_1-4t_3$, they move along $\Gamma M$.

\begin{table*}[t]
\caption{High-symmetry points and lines of $\pIII, \pIV, \pVI, \pIVm$ and $\pVIm$. ``Tunings'': lattice parameters that must be adjusted to reach the degenerate point. ``Splitting'': real critical points into which it separates (center + others). Model values with $t_1=1$.}
\label{tab:summary}
\centering\footnotesize
\begin{tabular}{@{}llllp{3.6cm}p{2.9cm}p{3.4cm}@{}}
\toprule
Group & Point & Site sym. & Orbifold & Degenerate point (tunings) & Splitting & Model (tuning) \\
\midrule
$\pIII$ & $\Gamma$ & $C_3$ & cone 3 & monkey saddle $D_4^-$ (1) & 1+3 & $t_p\cos\phi=-1/7$, $\phi\ne0,\pi$ \\
   & $K$, $K'$ & $C_3$ each & cones 3, 3 & monkey saddle (1, independent) & 1+3 & $t_p\cos(\phi\pm\pi/3)=-1/14$ \\
   & $M$ & $C_1$ & regular & no restriction & --- & --- \\
\midrule
$\pIV$ & $\Gamma$, $M$ & $C_4$ & cones 4, 4 & $X_9$, modulus $c$ (1) & 1+4+4 ($c>-1$), 1+4 ($c<-1$) & $c=t_2/2t_3$ \\
   & $X$ & $C_2$ & cone 2 & cusp $A_3$ (1), $A_5$ (2), $A_7$ (3) & 1+2, 1+2+2, \dots & $t_2=2t_3\mp1/2$ \\
\midrule
$\pVI$ & $\Gamma$ & $C_6$ & cone 6 & $|z|^4+\Re z^6$, $\mu=13$ (1) & 1+6+6 (warped ring) & $t_2=-1/3$ \\
   & $K$ & $C_3$ & cone 3 & monkey saddle (1) & 1+3 & $t_2=1/6$ \\
   & $M$ & $C_2$ & cone 2 & cusp (1), $A_5$ (2) & 1+2, 1+2+2 & $t_2=1/9$; $(5/27,1/18)$ \\
\midrule
$pIVm$ & $\Gamma$, $M$ & $C_{4v}$ & corners 4, 4 & as $\pIV$ (1) & points on mirror lines & $c=t_2/2t_3$ \\
   & $X$ & $C_{2v}$ & corner 2 & cusp (1); $X_9$ (2) & along a mirror line & $t_2=2t_3\mp1/2$; $t_4=-1/9$, $t_2=2t_3$ \\
   & $\Delta,Z,\Sigma$ & $C_{1v}$ & mirror edge & fold (1), cusp across (1), $D_4^\pm$ (2) & see Table~\ref{tab:mirror} & $D_4^-$: $(t_2,t_3,t_4)=(-\tfrac34,-\tfrac14,-\tfrac1{12})$ \\
\midrule
$\pVIm$ & $\Gamma$ & $C_{6v}$ & corner 6 & as p6 (1) & saddles on $\Gamma K$, minima on $\Gamma M$ & $t_2=-1/3$ \\
   & $K$ & $C_{3v}$ & corner 3 & monkey saddle (1) & saddles on $KM$ or $K\Gamma$ & $t_2=1/6$ \\
   & $M$ & $C_{2v}$ & corner 2 & cusp (1), $A_5$ (2) & along $KM$ or $\Gamma M$ & $t_2=1/9$; $(5/27,1/18)$ \\
   & edges & $C_{1v}$ & mirror edge & fold (1), cusp across (1), $D_4^\pm$ (2) & see Table~\ref{tab:mirror} & $D_4^-$: $(t_2,t_3,t_7)=(-\tfrac14,\tfrac12,\tfrac14)$ \\
\bottomrule
\end{tabular}
\end{table*}

\subsection{Transitions on a mirror line}\label{sec:p6mline}

On the edges the general analysis of Sec.~\ref{sec:mirror} applies, with the costs of Table~\ref{tab:mirror}. We illustrate it on $\Gamma K$, $\mathbf{k}=(k_0,0)$ with $0<k_0<4\pi/3$.

Again the minimal model is not enough. With $t_1$, $t_2$, $t_3$ only, every cusp across $\Gamma K$ falls on $t_2=2t_3$, where the iso-energy lines at $M$ are straight (Sec.~\ref{sec:p6K}), and its effective quartic coefficient vanishes, so the point is more degenerate than a cusp. We add the shell of length $\sqrt7$ with the same hopping $t_7$ on both mirror-related families, which keeps p6m. 

With $t_3=t_1/2$, the conditions for a fold along the line and for a cusp across it each define a curve in the $(t_2,t_7)$ plane parametrized by $k_0$, and the two curves cross where both eigenvalues of the inverse mass tensor vanish. At the midpoint $k_0=2\pi/3$ this happens at
\begin{equation}
(t_2,t_3,t_7)=\left(-\tfrac14,\ \tfrac12,\ \tfrac14\right)t_1,
\end{equation}
where the cubic part of the dispersion is proportional to $x^3-\tfrac13\,xy^2$: three distinct lines, a monkey saddle $D_4^-$ with $\mu=4$. 
Unlike the one at $K$, it has a single mirror, and its three lines are not at $120^\circ$. Its splitting follows Sec.~\ref{sec:p4mD4}: two saddles on the line, two off it, or three saddles and an extremum, depending on the direction of detuning (Fig.~\ref{fig:p6mlines}). The fold and the cusp across the line behave as in $\pIVm$. 

In both lattices the monkey saddle on a mirror line came out as $D_4^-$ at every position we scanned (18 positions on $\Delta$ of the square lattice, 9 on $\Gamma K$ here); $D_4^+$ is allowed by the symmetry but did not appear in these models. 

\subsection{Relation to the tables}

At the corners the entries of Ref.~\cite{Chandrasekaran2020} hold, with the same remark as for $\pVI$ at $\Gamma$: ``None'' refers to the catalogue, and one tuning still produces the thirteen-point warped ring. The mirror lines, not covered by the tables, follow Table~\ref{tab:mirror}.

\subsection{Topological reading}\label{sec:p6mtop}

In $*632$ the jumps are half those of $S^2(6,3,2)$: $\pm1/12$ at the corner $\Gamma$, $\pm1/6$ at $K$, $\pm1/4$ at $M$, $\pm1/2$ on a mirror edge. The sequences are those of Table~\ref{tab:p6seq}. On the side of the warped ring, the six minima are one point on the edge $\Gamma M$ and the six saddles one point on the edge $\Gamma K$: the sea is born as a half-disk on $\Gamma M$ ($+1/2$), becomes a strip from $\Gamma M$ to $\Gamma K$ that cuts off the corner $\Gamma$ ($-1/2$), and the corner enters ($+1/12$). At $K$ the three saddles of the monkey saddle are one boundary point, on $KM$ or on $K\Gamma$ according to the side of the tuning, followed or preceded by the corner $K$ ($+1/6$); the total is $-1/3=I/6$. 

For the monkey saddle on the edge $\Gamma K$ we do not give a global sequence: in the model of Sec.~\ref{sec:p6mline} its level coincides exactly, at the tuning, with that of $M$ (both $E=-t_1/2$, $\nu_c\simeq0.446$), a coincidence of this particular model that merges unrelated transitions. Its local reading is that of the square lattice above. 

\section{Summary}\label{sec:summary}

Table~\ref{tab:summary} collects the results. The pattern is that higher rotational symmetry makes the Fermi velocity vanish for free, forces an isotropic inverse effective-mass tensor, and therefore makes the degenerate point cheap (one tuning: the effective mass diverges in every direction at once) but of high order: four critical points merge at a threefold point, five or nine at a fourfold point, thirteen at a sixfold point. At twofold points and on mirror lines the inverse mass tensor can lose one eigenvalue at a time, and the cost depends on the direction of the divergence relative to the mirrors. In every case the cone point or corner of the orbifold is present independently of the tuning; what the tuning controls is how many ordinary Lifshitz transitions collapse onto it as the filling varies.

Topologically, each degenerate point is a single jump of the orbifold Euler characteristic of the sea, $I/h$, fixed by the index $I$ of the velocity field and by the site order $h$: $-2/3$ for the monkey saddle at a threefold cone, $+1/4$ or $-3/4$ at a fourfold cone according to the modulus of $X_9$, $+1/6$ at the sixfold cone, $\mp1/2$ for a cusp at a twofold cone, and half these values at the corresponding corners. Detuning splits the jump into the ordinary pieces, and the sign of the tuning parameter fixes their order in filling: either the sea first surrounds the singular point and then fills it, or a component containing the singular point appears first and then joins the rest. The separation between the pieces is a separation in filling; for the monkey saddle it scales as $\alpha^2$. In the minimal models the degenerate points at the sixfold point and at a fourfold point with a definite quartic sit at the bottom of the dispersion, so they determine the topology with which the Fermi sea is born.

\section{Discussion and comparison}\label{sec:discussion}

Where the local singularity and symmetry classifications overlap with Refs. \cite{Chandrasekaran2020} and \cite{YuanFu2020}, our results agree, reproducing, for example, $D_4^-$ at $\Gamma$ and $K$ in $\pIII$ 
(with time-reversal-symmetric $\pIII$ corresponding to $\pVI$ in \cite{Chandrasekaran2020}), $X_9$ at 
fourfold points and $A_{2n-1}$ at twofold points, and the $A$-series tuning behavior along mirror lines noted in \cite{YuanFu2020}. At the same time, basing the analysis in the orbifold classification of \cite{Zemba2025} shifts the emphasis from cataloging local critical points to following how Fermi-sea topologies succeed one another across the Brillouin zone as $\nu$ varies from $0$ to $1$, while pairing exact local expansions with explicit tight-binding models. This perspective makes several distinctions clear: it shows that a monkey saddle at $\Gamma$ in $\pIII$ requires broken time-reversal symmetry; it links the modulus of $X_9$ at fourfold points to distinct orbifold jumps ($+1/4$ vs. $-3/4$ in $S^2(4,4,2)$) and third-neighbor hopping; it identifies a single-tuning, thirteen-point warped-ring degeneracy at $\Gamma$ in $\pVI$ and $\pVIm$ that sits outside Ref. \cite{Chandrasekaran2020}'s catastrophe list and differs from the homogeneous sextic limit emphasized in \cite{YuanFu2020}, connecting its detuned side to ``Mexican hat'' dispersions; and on mirror lines—not covered in \cite{Chandrasekaran2020}'s tables—it establishes tuning costs across symmetry classes, shows that $E_7$ and $E_8$ cannot occur, and exhibits monkey saddles on mirror lines of both square and hexagonal lattices.


\section{Conclusions}\label{sec:conclusions}

We have studied the relations between local dispersion relations around high-symmetry points in momentum space 
with global Fermi-sea evolution in the flat orbifold $\mathbb{R}^2/\Gamma$, taking the orbifold topological classification of \cite{Zemba2025} as the organizing scheme across five wallpaper groups ($\pIII,\pVI,\pVI,\pIVm$ and $\pVIm$).
While local Taylor expansions and singularity theory determine how effective masses diverge and how degenerate 
 critical points split in energy and momentum, viewing the Fermi sea $S(\nu)/G$ inside the orbifold as the filling fraction $\nu$ varies from $0$ to $1$ shows how those local splittings assemble into global sequences of Lifshitz transitions.

From this perspective, high-symmetry points and lines acquire a direct geometric role as cone points, mirror corners, and mirror boundaries of the orbifold. Each degenerate point corresponds to a fixed net jump $\Delta\chi_{\text{orb}} = I/h$ in the orbifold Euler characteristic determined by the index $I$ of the velocity field and the site-symmetry order $h$, while detuning splits that jump into ordinary transitions whose ordering in $\nu$ is governed by the sign of the tuning parameter. Equally important, the examples across rotational and mirror-symmetric lattices show why $\chi_{\text{orb}}$ must be paired with component counts and enclosed singular points—and why, on mirror-bounded disk orbifolds, the orbifold structure itself rather than the underlying topological space tracks the physically meaningful changes of the Fermi sea.

Applied case-by-case, this synthesis recovers results compatible with catastrophe-theory and symmetry classifications while uncovering features that depend on symmetry, tuning count, or orbifold geometry: the necessity of broken time-reversal symmetry for a monkey saddle at $\Gamma$ in $\pIII$; the topological contrast between the two regimes of the $X_9$ modulus at fourfold points; the single-tuning thirteen-point warped ring at the sixfold point $\Gamma$ and its link to ``Mexican hat'' dispersion relations; and the behavior along mirror lines, where mirrors reduce tuning costs for multi-direction flat dispersions, forbid $E_7$ and $E_8$ singularities, and support monkey saddles. Extending this orbifold-based analysis to the remaining twelve wallpaper groups—beginning with the remaining mirror-corner groups and then turning to groups with glide reflections, whose absence of fixed points poses distinct questions for local versus global topology—is a natural next step.

All of the conclusions are consistent with the general analysis of \cite{moyzem}, in which the allowable forms of the potential dispersion relations 
as well as the topology and geometry of the Fermi sea \cite{Zemba2025} are determined by the discrete symmetries of the background lattice at 
high-symmetry points. These fit into Arnold's A-D-E catatrophe classification scheme in 2d \cite{Arnold1985}.

\section{AI Use Disclosure}\label{sec:AIdisclosure}
During the preparation of this work, the authors used Claude Opus 5.5 (Anthropic, 2026) to assist with 
exact symbolic expansions and numerical calculations, generating 
the Python scripts that produced the figures, tables and checks, and dfrating sections of the text,
The tool was directed using author-defined problems, equations and outlines of the paper. All AI-generated code and calculations were independently verified by the authors through analytical cross-checks and benchmark testing (Appendix \ref{app:verification}), and all text was thoroughly reviewed and edited. The authors take full responsibility for the accuracy and integrity of the final manuscript.

\section{Data availability}
The data that supports the findings of this article are not publicly available,
The scripts that generate the figures, tables and numerical checks are available from the authors upon reasonable request.

\vskip 0.5 cm


\appendix
\noindent
\section{Numerical methods}\label{app:verification}

All statements tagged as numerical were checked with the scripts distributed with this draft.

\emph{Symmetry of the models.} Each dispersion was evaluated at random points and compared with its images under rotations by $\pi/3$, $\pi/2$, $2\pi/3$, $\pi$ and under mirror lines at all multiples of $15^\circ$. The p3, p4 and p6 models have exactly the stated rotations and no mirror lines.

\emph{Expansions.} All Taylor coefficients quoted were obtained by exact symbolic expansion and conversion to $z$, $\zb$.

\emph{Milnor numbers.} $\mu$ was computed exactly as the order at $x=0$ of $\operatorname{Res}_y(f_x,f_y)$ after a generic rational linear change of coordinates, and cross-checked by counting solutions of $\nabla f=(t_1,t_2)$ for small generic $(t_1,t_2)$. Both methods reproduce the known values for $A_7$, $D_4$, $E_6$, $E_7$, $E_8$, $X_9$, $J_{10}$.

\emph{Critical points.} Found by Newton iteration from a polar grid of initial points around each high-symmetry point; Morse indices from the inverse mass tensor (Hessian).

\emph{Topological sequences.} For each model of Tables~\ref{tab:p3seq}--\ref{tab:p6seq} and Sec.~\ref{sec:p4mtop}, all critical points in the Brillouin zone were found by Newton iteration from a $90\times90$ grid of seeds in reduced coordinates, grouped into orbits of the point group, and their number checked against $\sum(-1)^\lambda=0$. The critical fillings are the fraction of a $2400\times2400$ grid of the torus below each critical level. Between consecutive levels we computed: $\chi(S)$ from the Morse sum and, independently, from the pixel complex of the sea on the grid (they agree in all intervals); the components of the sea on the torus with periodic identification, and their orbits under the point group; and $\chi(|S/G|)$ by Burnside's formula, with the fixed sets of rotations (points) and reflections (circles) evaluated on the grid. On the sphere orbifolds this agrees with $\chi_{\rm orb}$ plus the contributions of the cone points inside the sea in all intervals.

\end{document}